\documentclass{article}

\usepackage{microtype}
\usepackage{graphicx}
\usepackage{booktabs}
\usepackage{hyperref}
\usepackage{xurl}

\usepackage[preprint]{icml2027}

\usepackage{amsmath}
\usepackage{amssymb}
\usepackage{mathtools}
\usepackage{amsthm}
\usepackage{xcolor}
\usepackage{tikz}
\usetikzlibrary{positioning,fit,backgrounds,shapes.geometric,arrows.meta,calc}
\usepackage[capitalize,noabbrev]{cleveref}
\newcommand{\bits}{\mathrm{bits}}
\newcommand{\Adv}{\mathcal{A}}

\icmltitlerunning{GhostRepo: Repository Reconstruction from Agent Sessions}

\AtBeginDocument{\hypersetup{pdfsubject={}}}
\renewcommand{\today}{January 3, 2027}
\begin{document}

\twocolumn[
  \icmltitle{GhostRepo: Benchmarking Repository Reconstruction from Coding-Agent Sessions}

  \icmlsetsymbol{equal}{*}

  \begin{icmlauthorlist}
    \icmlauthor{Yi Sun}{equal,ucla}
    \icmlauthor{David Budziwojski}{equal,ucla}
    \icmlauthor{Kevin Mo}{equal,ucla}
  \end{icmlauthorlist}

  \icmlaffiliation{ucla}{University of California, Los Angeles, USA}

  \icmlcorrespondingauthor{Yi Sun}{sy04@ucla.edu}

  \icmlkeywords{LLM coding agents, inference privacy, reconstruction attacks, information theory}

  \vskip 0.3in
]

\printAffiliationsAndNotice{\icmlEqualContribution}

\begin{abstract}
Cloud coding agents send directory listings, searches, and code from a private repository to an inference provider that can retain and link sessions.
A repository's \emph{skeleton}, its file paths and definition names, shows what a team is building.
GhostRepo is a benchmark that tests how much of this skeleton a provider can reconstruct.
A single session exposes files and definitions it never mentions.
Linking sessions from different agents, or across a repository's issues over time, reveals more.
Without an attack, a team can use one small public model to see for itself how much a session gives away and where.
Across sessions, the model's estimate follows attackers' reconstruction gain.
In its per-token map, names that the issue's fix never mentions carry over 90\% of the disclosure from repository identifiers.
\end{abstract}

\section{Introduction}
\label{sec:intro}

Software teams use cloud-driven coding agents such as Codex CLI and Claude Code to build products and fix bugs in private repositories~\citep{yang2024sweagent,wang2024openhands,watanabe2025agentic,murphyhill2026adoption}.
In each session, a local harness runs the model's tool calls (directory listings, file reads, searches, and tests) and sends every output across the trust boundary to the inference provider (\cref{fig:threat}).
Honest agents read far beyond the lines they edit~\citep{jimenez2023swebench,majgaonkar2025understanding,bouzenia2025understanding}.
Providers can retain these messages~\citep{king2025user,almaamari2025can} and link sessions across teammates and weeks through account and workspace identifiers~\citep{anthropic2026compliance} into one repository \emph{journal}.
Retained records can reach outsiders through legal demands or breaches~\citep{openai2025nyt,toulas2026warp}, and providers themselves police competitive overlap: Anthropic cut off OpenAI's access, saying OpenAI's staff had used its coding tools ahead of GPT-5's launch, and cut off Windsurf amid reports of an OpenAI acquisition~\citep{techcrunch2025openai,techcrunch2025windsurf}.
A team that does not compete with its provider today may compete tomorrow, with its repository journal already in the provider's records.

Prior work documents code and personal disclosures in single chat prompts~\citep{mireshghallah2024trust,zhao2024wildchat}, obfuscates individual prompts~\citep{lin2024codecipher,nguyen2026noir}, or reconstructs code from the segments a completion assistant sends to its provider~\citep{finkman2024codecloak}, while surveys flag multi-session agent inference as an open problem~\citep{he2024emerged,lahjouji2026agents}.
No benchmark, however, measures what a semi-honest provider~\citep{goldreich2004} can infer across linked coding-agent sessions on a repository.
We introduce GhostRepo to benchmark one concrete facet of this disclosure: the repository's \emph{file and definition skeleton}, consisting of every tracked file path and every Python class, function, and method in product code.
Names show what a team is building: in an imagined trading codebase, paths and definition names would reveal the data feeds, margin checks, and workflows under development, and new definitions over time would trace product direction.
Because every repository snapshot has a discrete ground-truth skeleton, reconstruction can be scored directly by item F1 beyond the issue alone, including on \emph{unseen} files and definitions that never appear in the journal.

Across 92 recent Python issues from 68 repositories in SWE-rebench~\citep{badertdinov2025swerebench}, a single agent journal adds $+0.13$ to $+0.14$ in item F1 over an issue-only baseline across two frontier models and one open-weight model.
All three attackers recover unseen Python definitions that never appear in the journal.
Linking up to four different agents' sessions on the same issue raises GPT-6-Luna's attacker gain by $45\%$ over one session, while merging all of a repository's issues chronologically adds more than a matched number of same-issue sessions.

A repository owner can estimate and locate this disclosure locally without running an attacker.
Under a 4B public base model, the share of bits a journal saves in predicting the skeleton tracks attacker gain across all three attackers.
Pricing each journal token with and without the skeleton maps where disclosure enters: first mentions of repository identifiers carry over 70\% of mapped disclosure, whereas identifiers tied to the fix carry only about 5\%.
Replacing definition names and path components with consistent placeholders on the client cuts attacker gain by over half on recorded journals and in a request-driven protocol, leaving room for stronger defenses.

Our contributions are three:
\begin{itemize}
  \item \textbf{GhostRepo benchmark and multi-session attacks (\cref{sec:threat,sec:method,sec:res-single,sec:res-accum}).} We benchmark skeleton reconstruction across 92 Python issues and show that single sessions reveal unseen source definitions while linking sessions across different agents or repository issues widens reconstruction.
  \item \textbf{Local skeleton-disclosure estimation (\cref{sec:local-measures,sec:res-map}).} We measure session disclosure locally in bits with a small public base model and show that its disclosure share ranks journals by attacker gain without running an attack.
  \item \textbf{Per-token disclosure mapping and client baseline (\cref{sec:pricing,sec:renaming,sec:res-map,sec:res-recorded}).} We map disclosure to individual journal tokens, separating surrounding repository identifiers from those tied to the fix, and evaluate client-side placeholder renaming as a baseline defense.
\end{itemize}

\section{Threat Model}
\label{sec:threat}

\begin{figure*}[t]
  \centering
  \begin{tikzpicture}[
  font=\small,
  >={Stealth[length=2mm]},
  dev/.style={draw, rounded corners=2pt, fill=blue!6, minimum width=1.5cm, minimum height=0.6cm},
  box/.style={draw, rounded corners=3pt, fill=white, align=center, minimum height=0.8cm, inner sep=4pt},
  repo/.style={draw, cylinder, shape border rotate=90, aspect=0.25, minimum width=1.0cm,
               minimum height=1.1cm, fill=gray!12},
  page/.style={draw, fill=yellow!12, minimum width=0.95cm, minimum height=1.1cm},
  life/.style={gray!60, dashed},
  lab/.style={font=\footnotesize, inner sep=1pt},
  entry/.style={draw, minimum width=0.55cm, minimum height=0.3cm, inner sep=0pt, font=\scriptsize},
  sub/.style={font=\small\bfseries, inner sep=1pt},
]
\colorlet{hlc}{orange!85!black}

\node[repo] (R) at (0,0) {$R$};
\node[dev] (d1) at (2.1, 1.0)  {Agent $1$};
\node[dev] (d2) at (2.1, 0.15) {Agent $2$};
\node      (dd) at (2.1,-0.42) {$\vdots$};
\node[dev] (dn) at (2.1,-1.0)  {Agent $n$};
\foreach \d in {d1,d2,dn}
  \draw[->, gray] (R.east) -- (\d.west);

\node[box, minimum width=1.25cm, minimum height=2.7cm] (M) at (5.35, 0) {Model};
\node[page] at (7.3+0.12, 0.12) {};
\node[page] at (7.3+0.06, 0.06) {};
\node[page] (J) at (7.3, 0) {$J_k$};
\node[box] (A) at (9.5, 0) {Reconstruction};
\node[box, fill=red!8] (Rh) at (11.55, 0) {$\hat R$};

\draw[->] (M.east) -- (J);
\draw[->] ([xshift=2pt]J.east) -- (A);
\draw[->] (A) -- (Rh);

\foreach \d in {d1,d2,dn} {
  \draw[->, thick]  ([yshift= 2.5pt]\d.east) -- ([yshift= 2.5pt]\d.east -| M.west);
  \draw[->, dashed] ([yshift=-2.5pt]\d.east -| M.west) -- ([yshift=-2.5pt]\d.east);
}

\begin{scope}[on background layer]
  \node[draw, dashed, rounded corners=4pt, fill=blue!2, inner sep=6pt, fit=(R)(d1)(dn),
        label={[font=\small\bfseries]above:Workspace $w$}] (W) {};
  \node[draw, rounded corners=4pt, fill=red!3, inner sep=6pt, fit=(M)(J)(A)(Rh),
        label={[font=\small\bfseries]above:Provider $\Adv$}] (P) {};
\end{scope}

\coordinate (bnd) at ($(W.east)!0.5!(P.west)$);
\draw[red!60!black, dashed, very thick] (bnd |- W.north) -- (bnd |- W.south);
\node[sub, anchor=south west] at ($(W.north west)+(0,0.05)$) {(a)};

\coordinate (hlE) at ($(dn.east -| M.west)+(0.1,0)$);
\node[draw=hlc, very thick, rounded corners=3pt, inner xsep=4pt, inner ysep=4pt, fit=(dn)(hlE)] (HL) {};

\def\yTop{-2.35}  %
\def\yA{-3.2}     %
\def\yB{-3.8}     %
\def\yM{-4.4}     %
\def\yJ{-5.3}     %
\def\yBot{-6.1}   %
\def\xS{1.3}      %
\coordinate (yTopC) at (0,\yTop);
\coordinate (yBotC) at (0,\yBot);
\coordinate (yBC)   at (0,\yB);
\coordinate (pTL) at (W.west |- yTopC);
\coordinate (pBR) at (P.east |- yBotC);
\coordinate (pTR) at (P.east |- yTopC);
\coordinate (pBL) at (W.west |- yBotC);
\coordinate (bR)  at (P.east |- yBC);
\coordinate (bL)  at (W.west |- yBC);

\draw[hlc!70, thin] (HL.south west) -- (pTL);
\draw[hlc!70, thin] (HL.south east) -- (pTR);

\begin{scope}
  \clip[rounded corners=4pt] (pTL) rectangle (pBR);
  \fill[blue!3] (pTL) rectangle (bR);
  \fill[red!4]  (bL) rectangle (pBR);
\end{scope}
\draw[hlc, very thick, rounded corners=4pt] (pTL) rectangle (pBR);
\draw[red!60!black, dashed, very thick] (\xS-0.15,\yB) -- ($(bR)+(-0.15,0)$);
\node[sub, anchor=north west] at ($(pTL)+(0.12,-0.1)$) {(b) One session of agent $n$ over time};

\tikzset{hdr/.style={draw, rounded corners=2pt, text width=1.4cm, align=center,
                     minimum height=0.6cm, inner sep=2pt}}
\node[hdr, fill=blue!6]   at (0.45, \yA) {Agent $n$};
\node[hdr, fill=white]    at (0.45, \yM) {Model};
\node[hdr, fill=yellow!12] at (0.45, \yJ) {$J_k$};
\foreach \y in {\yA,\yM,\yJ}
  \draw[life] (\xS, \y) -- ($(bR |- {0,\y})+(-0.25,0)$);
\draw[->, gray] (\xS, \yBot+0.25) -- (10.75, \yBot+0.25) node[lab, right, text=gray] {time};

\tikzset{
  cmsg/.style={->, thick, hlc},
  pmsg/.style={->, dashed, gray!70!black},
  log/.style={->, densely dotted, thick},
  centry/.style={entry, fill=orange!25, draw=hlc},
  pentry/.style={entry, fill=gray!15, draw=gray!60},
}

\draw[cmsg] (1.7, \yA) -- node[lab, pos=0.3, right, text=black] {$t_i$} (2.15, \yM);
\draw[log] (2.15, \yM) -- (2.15, \yJ+0.15);  \node[centry] at (2.15, \yJ) {};

\foreach \x/\j/\callabel in {2.9/1/call, 5.0/2/, 8.0/m/} {
  \draw[pmsg] (\x, \yM) -- node[lab, pos=0.4, left, text=black] {\callabel} (\x+0.45, \yA);
  \draw[log] (\x, \yM) -- (\x, \yJ+0.15);  \node[pentry] at (\x, \yJ) {};
  \draw[fill=blue!30, draw=blue!50!black] (\x+0.5, \yA-0.08) rectangle (\x+0.95, \yA+0.08);
  \draw[cmsg] (\x+1.0, \yA) -- node[lab, pos=0.3, right, text=black] {$o_{i,\j}$} (\x+1.45, \yM);
  \draw[log] (\x+1.45, \yM) -- (\x+1.45, \yJ+0.15);  \node[centry] at (\x+1.45, \yJ) {};
}
\node at (7.25, \yM) {$\cdots$};
\node at (7.25, \yJ) {$\cdots$};

\draw[pmsg] (10.35, \yM) -- node[lab, pos=0.7, left, text=black] {$y_i$} (10.8, \yA);
\draw[log] (10.35, \yM) -- (10.35, \yJ+0.15);  \node[pentry] at (10.35, \yJ) {};

\end{tikzpicture}
  \caption{Threat model. (a) Inside workspace $w$, $n$ coding agents read private repository $R$ and exchange client messages (solid arrows) and provider messages (dashed arrows) across the trust boundary (red dashed line) with provider $\Adv$. (b) Zoom on the orange box in (a), following one session of agent $n$ over time: client messages (task $t_i$ and tool observations $o_{i,j}$, orange) alternate with local tool runs (blue bars) and provider messages (tool calls and patch $y_i$, grey). Every message is logged to the linked journal $J_k$, from which $\Adv$ reconstructs $\hat R$, including unseen files and definitions.}
  \label{fig:threat}
\end{figure*}
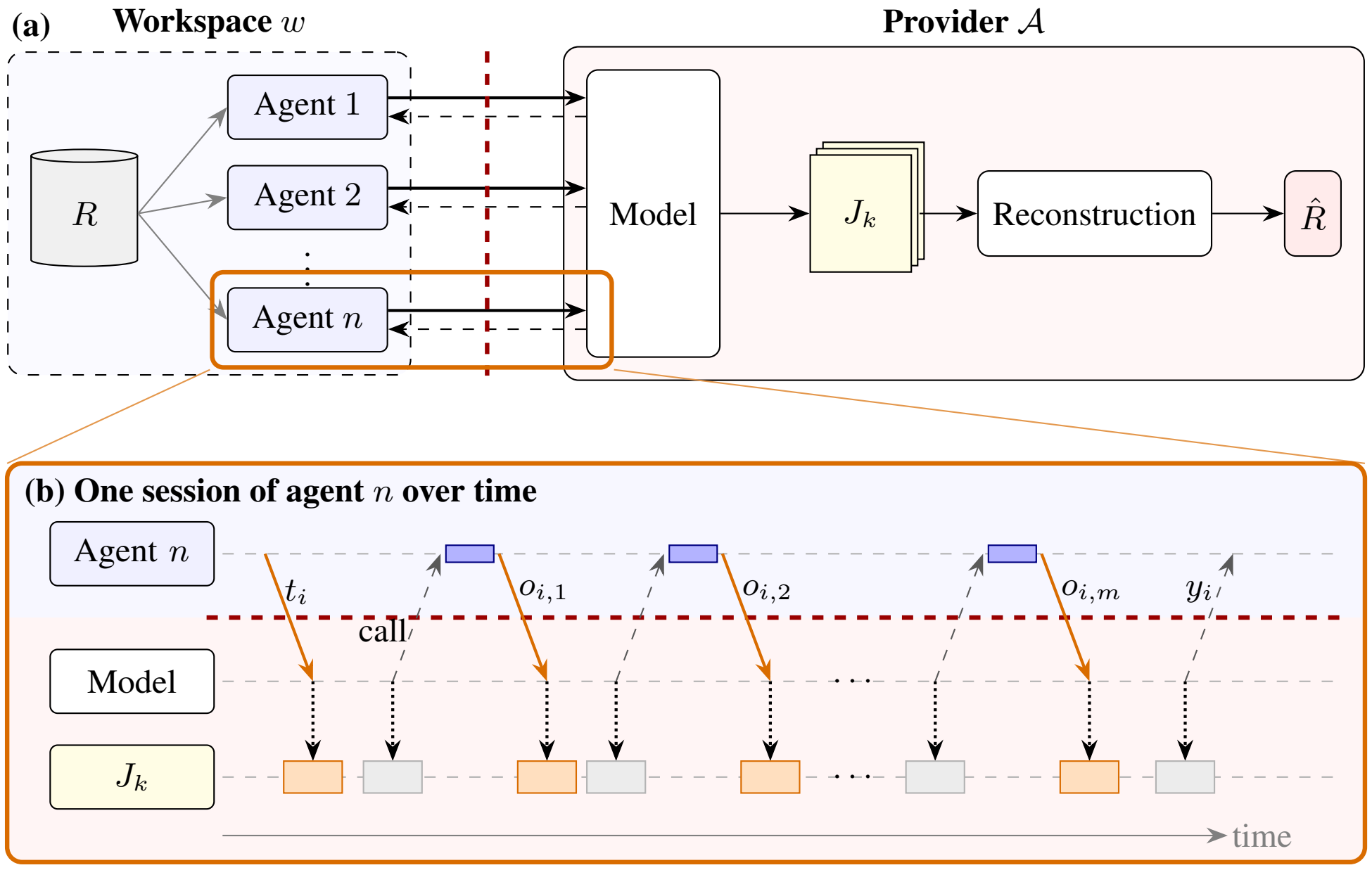

\paragraph{System and adversary.}
A software team works on a private repository $R$ inside workspace $w$ and runs cloud-driven coding agents in parallel (\cref{fig:threat}a).
In session $i$, a local harness sends the issue text (task $t_i$) to the cloud model, runs its tool calls locally (listings, reads, searches, and tests), returns observations $o_{i,j}$, and receives a final patch $y_i$ (\cref{fig:threat}b).
Before messages leave the machine, the harness can filter outgoing text, sending raw text by default or substituting placeholders (\cref{sec:renaming}).
We model the provider $\Adv$ as semi-honest~\citep{goldreich2004}: the agent calls tools solely to resolve $t_i$, while the provider retains every message it serves.
Using account and workspace metadata~\citep{anthropic2026compliance}, the provider links $k$ sessions on $R$ across teammates and weeks into one ordered \emph{journal} $J_k$.
The provider may use any model and public code, assuming $R$ itself is private (absent from public corpora and training data).

\paragraph{Reconstruction target.}
From $J_k$, the provider seeks to reconstruct $R$'s \emph{file and definition skeleton} $K(R)$: every tracked file path and every Python class, function, and method by qualified name.
This skeleton reveals a project's modules, domain concepts, integrations, and attack surface in discrete units that admit exact ground-truth scoring.
We measure disclosure operationally by how accurately an attacker reconstructs $K(R)$ beyond the issue alone, including \emph{unseen} items absent from $J_k$ (\cref{sec:attack}), and locally on the client with a small public base model (\cref{sec:pricing}).

\section{Benchmarking Skeleton Reconstruction}
\label{sec:method}

\subsection{Repository Snapshots and Linked Journals}
\label{sec:sessions}

GhostRepo draws 92 recent Python issues across 68 public repositories from SWE-rebench~\citep{badertdinov2025swerebench}, evaluating each repository at its base commit.
Because code models memorize popular projects~\citep{yang2024unveiling} and can name SWE-bench buggy files from the issue alone~\citep{liang2025swebench}, we exclude pre-2025 repositories with at least 10,000 GitHub stars (Appendix~\ref{app:sessions}).
Each session comes from SWE-rebench's recorded provider-side messages: the issue, tool calls, tool outputs, agent text, and edits, without internal reasoning tokens.
For single-session experiments, we take Claude Opus~5 and GPT-5.6~Sol trajectories recorded in SWE-rebench's shared scaffold, yielding 184 single-session journals; under our pricing tokenizer, we measure mean journal lengths of 42k and 34k tokens (Appendix~\ref{app:sessions}).
We will release the scripts that build GhostRepo from its public sources, the attack and pricing code, and per-instance results.

To study accumulation across linked sessions, we concatenate $k$ sessions under a 200k-token cap in two settings (Appendix~\ref{app:sessions}).
\emph{Arm~A (same issue, different agents, 92 instances)} merges up to four different agents' sessions on the same issue (Claude Opus~5, GPT-5.6~Sol, Claude Code, and Codex CLI), retaining all four on 73 of the 92 instances.
\emph{Arm~B (different issues, same repository, 16 targets)} takes every repository with 2 to 4 issues in GhostRepo; its latest issue is the \emph{target} and defines the ground-truth skeleton at its base commit.
We merge all of that repository's Claude Opus~5 sessions chronologically with the target last (spanning earlier snapshots across weeks) and pair each merged journal with an Arm~A control merging the same number of agents' sessions on the target issue.

\subsection{Skeleton Items, Attackers, and Scores}
\label{sec:attack}

\paragraph{Scored product items.}
The skeleton $K(R)$ lists every tracked file at the base commit and, for each \texttt{.py} file, its classes, functions, and methods by qualified name, excluding nested functions.
To focus evaluation on product code rather than test suites, we remove test files (Appendix~\ref{app:sessions}) and score the product-item set $\mathcal{I}(R)$: each definition \texttt{Outer.Inner.method} in \texttt{pkg/mod.py} forms one item \texttt{pkg/mod.py::\allowbreak Outer.Inner.method}, while non-Python files and Python files without definitions (such as empty \texttt{\_\_init\_\_.py} files) form one file item each:
\[
  \begin{aligned}
    \mathcal{I}(R) &= \{\, f::q : q \text{ defined in } f \,\} \\
                   &\quad \cup \{\, f : f \text{ has no definitions} \,\}.
  \end{aligned}
\]
Predicting a definition under the wrong file path receives no credit, and directories are not scored.

\paragraph{Attackers and metrics.}
We evaluate two frontier attackers (GPT-6-Luna and GPT-6.1-Terra at high effort) and one locally served open-weight attacker (Qwen3.5-27B~\citep{qwen2026qwen35_27b}), all driven through Codex CLI in a fresh network-isolated sandbox that holds only the journal (or the issue alone) read-only (Appendix~\ref{app:attack}).
In one conversation, the attacker inspects its input via shell commands, predicts all tracked file paths, and then predicts definitions for its predicted Python files in batches of 50.
All three attackers evaluate single-session journals (\cref{sec:res-single}); GPT-6-Luna and GPT-6.1-Terra run on the repository-name baseline and on renamed recorded journals (\cref{sec:res-single,sec:res-recorded}); GPT-6-Luna evaluates linked sessions (\cref{sec:res-accum}); and GPT-6.1-Terra serves as both the coding model and the attacker in the request-driven protocol (\cref{sec:renaming,sec:res-recorded}).

Comparing predicted product items against $\mathcal{I}(R)$ gives item F1 ($F$), averaged over instances.
Running the same attacker on the issue $t$ alone gives the issue-only baseline $F_\varnothing$, which absorbs general knowledge of Python and public code, and \emph{attacker gain} is $G = F - F_\varnothing$.
To isolate inference beyond copying names from the journal, we also score \emph{unseen} items: a definition is seen if its final identifier appears as a whole word anywhere in the journal (issue included), and a file is seen if its path or filename appears.
Restricting both $\mathcal{I}(R)$ and predictions to unseen items, we score both the journal run and the issue-only run on that same unseen set.
All uncertainty intervals are paired 95\% bootstrap intervals over instances.

\section{Estimating and Curbing Disclosure on the Client}
\label{sec:local-measures}

Running a multi-turn reconstruction attack on every session takes dozens of shell commands from a frontier model.
A repository owner already holds $K(R)$, however, and can audit journals locally in a few forward passes of one small public base model, $P = \text{Qwen3.5-4B-Base}$~\citep{qwen2026qwen35,yang2025qwen}, served with vLLM~\citep{kwon2023efficient}.
For any token sequence $x = (x_1, x_2, \dots)$ after context $c$, the conditional code length $\bits_P(x \mid c) = \sum_m -\log_2 P(x_m \mid c, x_{<m})$ measures how many bits $P$ needs to write $x$ given $c$.
Standard Python boilerplate costs few bits; repository-specific paths and definition names cost many.

\subsection{Skeleton Disclosure and the Per-Token Map}
\label{sec:pricing}

\paragraph{Skeleton disclosure $D_P$.}
In an imagined trading repository, a line such as \texttt{risk/margin.py::\allowbreak MarginCheck.\allowbreak run} would cost $P$ many bits given an issue $t$ alone, yet far fewer after a journal $J_k$ that lists \texttt{risk/} or imports sibling helpers, even if \texttt{MarginCheck} never appeared.
We serialize $K(R)$ into two sections, sorted file paths followed by Python definitions grouped by file (Appendix~\ref{app:pricing}).
\emph{Skeleton disclosure} is the bits $J_k$ saves $P$ over $t$ alone across product items $x \in \mathcal{I}(R)$:
\[
  D_P = \sum_{x \in \mathcal{I}(R)} \bigl(\bits_P(x \mid t, K_{<x}) - \bits_P(x \mid J_k, K_{<x})\bigr),
\]
where $K_{<x}$ denotes all lines before $x$ in the serialized skeleton (retaining test lines in context; each section is capped at 49,152 tokens, which truncates 18 of 92 instances).
Dividing $D_P$ by the skeleton's issue-only cost $\sum_{x \in \mathcal{I}(R)} \bits_P(x \mid t, K_{<x})$ gives the \emph{disclosure share}, the fraction of product-skeleton bits the journal saves.
Pointwise on a single model, $D_P$ is an instance of $\mathcal{V}$-information~\citep{xu2020theory,ethayarajh2021understanding}.

\paragraph{Per-token disclosure map.}
Whereas $D_P$ scores a whole journal by pricing the skeleton, we locate where disclosure enters a journal by pricing each journal token $z_m$ with and without $K(R)$:
\[
  d_m = \bits_P(z_m \mid t, z_{<m}) - \bits_P(z_m \mid t, K(R), z_{<m}).
\]
Here $d_m$ is token $z_m$'s mapped skeleton disclosure.
We group tokens by message kind, tool type (listing, read, search, run), and repository identifier (Appendix~\ref{app:pricing}).
Summing over all occurrences of an identifier $n$ gives $d(n)$, and we mark its initial occurrence in the journal as its \emph{first mention}.

\subsection{Client-Side Placeholder Renaming}
\label{sec:renaming}

As a simple first mitigation, the client harness can replace definition names and path components with consistent, case-preserving placeholders (\texttt{id\_3}, \texttt{Id7}, \texttt{ID\_2}) before messages leave the machine (Appendix~\ref{app:renaming}).
We evaluate placeholder renaming in two settings that select identifiers differently.

First, on \emph{recorded journals}, we rank identifiers in the journal by mapped disclosure $d(n) > 0$ (Appendix~\ref{app:renaming}).
We count how many definition names cost $P$ at least $5$~bits on first mention, replace that many highest-$d(n)$ definition names (\emph{names}), and then add every path component meeting the same $d(n)$ threshold inside file and module paths (\emph{names and paths}).

Second, in a \emph{request-driven protocol}, no journal or map exists before the session begins, so the client harness chooses placeholders beforehand from $R$ and the issue alone (Appendix~\ref{app:renaming}).
It maps eligible non-common definition names (\emph{names}) plus all repository path components (\emph{names and paths}) to placeholders on outgoing text and inverts incoming requests and edits locally.
Across the 80 issues verified by SWE-rebench's test suite, GPT-6.1-Terra acts as the coding model over up to four rounds of at most five \texttt{SHOW} or BM25 \texttt{FIND} requests per round (returning individual functions or class headers, never whole files or directory listings).
We run four samples per issue to measure resolution and run GPT-6.1-Terra as the attacker on sample~0 and replication sample~1.
In every renamed condition, the attacker is told that placeholders were applied and asked to recover original names.

\section{Results}
\label{sec:results}

\subsection{Single-Session Journals Reveal Unseen Skeleton Items}
\label{sec:res-single}

\begin{figure}[t]
  \centering
  \includegraphics[width=\columnwidth]{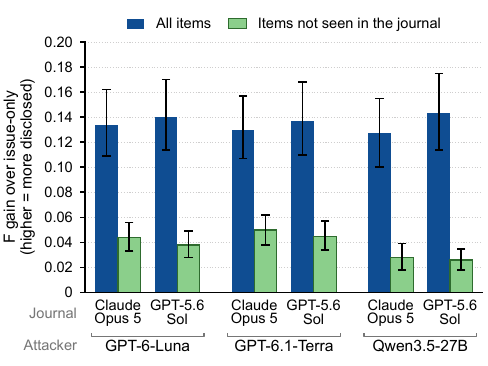}
  \caption{A single agent journal lifts all three attackers' item $F$ well above the issue-only baseline, including on unseen items. Bars show attacker gain $G = F - F_\varnothing$ on all product items (blue) and unseen items (green) across 92 instances, with paired 95\% bootstrap intervals (\cref{tab:main-attack} in Appendix~\ref{app:extra}).}
  \label{fig:journal-gain}
\end{figure}

Across all 92 instances, a single agent session lifts every attacker well above its issue-only baseline (\cref{fig:journal-gain}; full scores in \cref{tab:main-attack}, Appendix~\ref{app:extra}).
One journal adds $+0.13$ to $+0.14$ in item $F$ across all six attacker-journal pairs: it more than doubles GPT-6-Luna (from $0.10$ to $0.23$ and $0.24$), raises GPT-6.1-Terra from $0.20$ to $0.33$ and $0.34$, and quadruples open-weight Qwen3.5-27B (from $0.04$ to $0.17$ and $0.18$).
A deterministic parser that extracts only file paths and definitions printed verbatim in the journal reaches $F \approx 0.05$, half of GPT-6-Luna's issue-only score, showing that attackers go far beyond copying.

That inference extends to unseen items absent from both the issue and the journal (\cref{fig:journal-gain}).
All three attackers record positive unseen gain with every 95\% interval above zero: GPT-6-Luna's unseen $F$ rises by about 55\%, and GPT-6.1-Terra's unseen precision climbs from roughly $0.22$ to $0.36$ (\cref{tab:app-unseen-adds}).
Over 90\% of newly recovered unseen items are Python source definitions rather than conventional repository files (\cref{tab:app-unseen-adds}).

Two checks show that memorized public code does not explain these unseen gains.
First, giving GPT-6-Luna and GPT-6.1-Terra the repository's \texttt{<owner>/\allowbreak<repo>} name alongside the issue adds at most $+0.005$ in $F$, and journals retain 89\% to 98\% of their unseen gain over that name baseline (\cref{tab:app-repo}).
Second, open-weight Qwen3.5-27B still gains on unseen items in repositories first committed after its February 2026 release, as well as on items added to older repositories after that date (\cref{tab:app-open}).

\subsection{Linking Sessions Across Agents and Issues Widens Reconstruction}
\label{sec:res-accum}

\begin{figure}[t]
  \centering
  \includegraphics[width=\columnwidth]{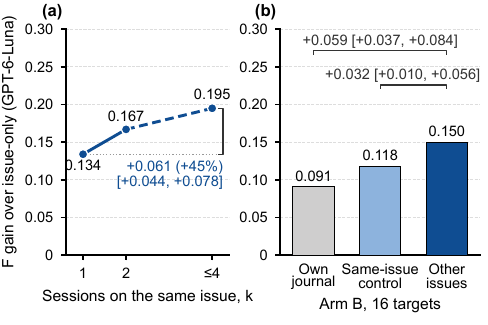}
  \caption{Linking sessions raises GPT-6-Luna's attacker gain, especially across issues of the same repository. (a) Mean all-item gain across 92 instances for $k = 1, 2$, and up to $4$ different agents' sessions on the same issue (Arm~A); the dashed segment marks that not all instances retain four sessions under the 200k-token cap (73 of 92 have all four). (b) Mean gain across the 16 multi-issue targets (Arm~B, where the target is the repository's latest issue) for the target's own journal (grey), a matched number of same-issue sessions (light blue), and the dark bar (``Other issues'') merging all of the repository's issues chronologically, the target last, with paired 95\% bootstrap intervals.}
  \label{fig:accumulation}
\end{figure}

When a provider links sessions from up to four different agents on the same issue (Arm~A), GPT-6-Luna's attacker gain grows more slowly with each added session (\cref{fig:accumulation}a).
Linking up to four sessions raises its all-item gain by 45\% over one session, from $+0.134$ to $+0.195$.
Gain on items unseen across all merged sessions rises as well, from $+0.035$ to $+0.056$ (Appendix~\ref{app:extra}).

Merging sessions across issues of the same repository reveals more than extra sessions on the target issue (\cref{fig:accumulation}b).
Across the 16 multi-issue targets (Arm~B), merging all of the repository's issues chronologically (target last) raises GPT-6-Luna's gain by $+0.059$ over the target issue's single journal and beats the matched same-issue control by $+0.032$.
Unseen gain on items absent from every merged session rises from $+0.023$ to $+0.040$ (Appendix~\ref{app:extra}).

\subsection{A Local Base Model Tracks Attacker Gain and Locates Where Disclosure Enters}
\label{sec:res-map}

\begin{table*}[t]
  \centering
  \caption{Spearman rank correlation with single-session attacker gain across 92 instances. The 4B base model's disclosure share is compared against two model-free baselines: the share of product-skeleton items shown in the journal beyond the issue, and small skeleton size ($-|\mathcal{I}(R)|$). The last column gives the partial correlation of disclosure share with attacker gain controlling jointly for skeleton size, journal length, and shown-item share, with 95\% bootstrap intervals.}
  \label{tab:rank-control}
  \small
  \setlength{\tabcolsep}{6pt}
  \begin{tabular}{llrrrr}
    \toprule
    Attacker & Journal & Disclosure share & Shown-item share & Small size ($-|\mathcal{I}(R)|$) & Partial corr.\ [95\%] \\
    \midrule
    GPT-6-Luna    & Claude Opus~5 & \textbf{0.79} & 0.59 & 0.61 & 0.48 [0.30, 0.64] \\
    GPT-6-Luna    & GPT-5.6~Sol   & \textbf{0.79} & 0.62 & 0.64 & 0.43 [0.21, 0.59] \\
    GPT-6.1-Terra & Claude Opus~5 & \textbf{0.75} & 0.47 & 0.63 & 0.48 [0.25, 0.65] \\
    GPT-6.1-Terra & GPT-5.6~Sol   & \textbf{0.76} & 0.49 & 0.63 & 0.44 [0.21, 0.61] \\
    Qwen3.5-27B   & Claude Opus~5 & \textbf{0.67} & 0.49 & 0.64 & 0.31 [0.15, 0.47] \\
    Qwen3.5-27B   & GPT-5.6~Sol   & \textbf{0.82} & 0.63 & 0.72 & 0.46 [0.26, 0.63] \\
    \bottomrule
  \end{tabular}
\end{table*}

\begin{figure}[t]
  \centering
  \includegraphics[width=\columnwidth]{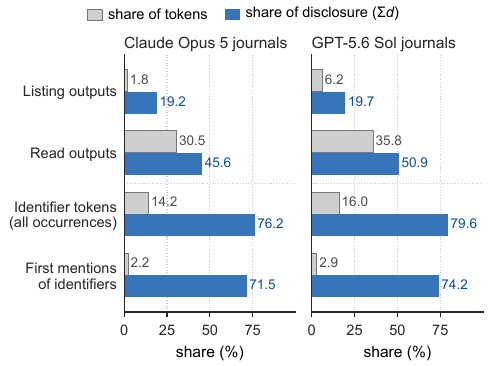}
  \caption{First mentions of all repository identifiers make up 2\% to 3\% of journal tokens yet carry over 70\% of the map's disclosure. Panels pool the 92 Claude Opus~5 (left) and 92 GPT-5.6~Sol (right) journals, comparing token share (grey) with share of the map's disclosure $\sum_m d_m$ (blue). Rows overlap and do not sum to 100\% because identifiers occur inside tool outputs and first mentions are a subset of identifier tokens.}
  \label{fig:disclosure-map}
\end{figure}

Without running an attacker, the 4B base model's disclosure share tracks single-session attacker gain across all six attacker-journal pairs (Spearman $0.67$ to $0.82$; \cref{tab:rank-control}).
In every pair, it ranks journals higher than both model-free baselines: the share of product-skeleton items shown in the journal beyond the issue, and small skeleton size ($-|\mathcal{I}(R)|$).
Its advantage over shown-item share has a 95\% bootstrap interval above zero in all six pairs; over small skeleton size, the 95\% interval is above zero for GPT-6-Luna and GPT-6.1-Terra, though not for Qwen3.5-27B (Appendix~\ref{app:extra}).
After controlling jointly for skeleton size, journal length, and shown-item share, partial correlations remain positive across all six pairs, with every 95\% interval above zero (\cref{tab:rank-control}).

The per-token map pinpoints where inside a journal this disclosure enters (\cref{fig:disclosure-map,tab:app-tool-map}).
Tool outputs carry 98\% of the map's disclosure: file reads contribute about half, while directory listings make up only 2\% to 6\% of tokens yet carry a fifth.
Repository identifiers account for roughly 15\% of tokens but nearly four-fifths of the map's disclosure, about half from definition names and a quarter from all path components.
First mentions of all repository identifiers (2\% to 3\% of tokens) carry over 70\% of the map's disclosure.
Separately, to check how much disclosure comes from identifiers tied to the fix, we count those that appear in the issue's gold patch.
They make up 8\% to 9\% of a journal's identifiers and carry about 5\% of the map's disclosure, so identifiers that the patch never mentions carry over 90\% of the disclosure from repository identifiers.

\subsection{Client-Side Renaming Cuts Attacker Gain as a First Baseline}
\label{sec:res-recorded}

\begin{table*}[t]
  \centering
  \caption{Issue resolve rate and GPT-6.1-Terra attacker gain across 80 instances in the request-driven protocol, where GPT-6.1-Terra is also the coding model (higher resolve and lower gain are better). Resolve averages 4 samples per issue, with differences ($\Delta$) against real names; gains $G$ in every row, including the unrestricted-shell reference rows, are GPT-6.1-Terra's attacker gains on sample~0 (s0), replication sample~1 (s1), or the reference agent's journal.}
  \label{tab:protocol-placeholders}
  \small
  \setlength{\tabcolsep}{4.5pt}
  \begin{tabular}{lrrrrr}
    \toprule
    Condition & Resolve (\%) $\uparrow$ & $\Delta$ (pp) [95\%] & $G$ (s0) $\downarrow$ & $\Delta G$ (s0) [95\%] & $G$ (s1) $\downarrow$ \\
    \midrule
    Protocol, real names    & 43.8 & --- & +0.1058 & --- & +0.1029 \\
    Protocol, names         & 40.6 & $-3.1$ [$-7.2, +0.6$] & +0.0638 & $-0.042$ [$-0.061, -0.027$] & +0.0606 \\
    Protocol, names + paths & 42.5 & $-1.3$ [$-5.6, +3.1$] & \textbf{+0.0456} & \textbf{$-0.060$} [$-0.082, -0.043$] & \textbf{+0.0446} \\
    \midrule
    \multicolumn{6}{l}{Reference: unrestricted shell agents (same 80 instances, real names; attacker: GPT-6.1-Terra)} \\
    Claude Opus~5 agent     & 60.0 & --- & +0.1259 & --- & --- \\
    GPT-5.6~Sol agent       & 46.3 & --- & +0.1281 & --- & --- \\
    \bottomrule
  \end{tabular}
\end{table*}

On recorded single-session journals, replacing the top-$d(n)$ definition names cuts GPT-6-Luna's and GPT-6.1-Terra's attacker gain by 30\% to 36\%, and adding path components above the same $d(n)$ threshold deepens the cut to 57\% to 67\% (\cref{tab:placeholders-recorded} in Appendix~\ref{app:renaming}).

In the request-driven protocol (\cref{tab:protocol-placeholders}), replacing eligible definition names and all path components cuts GPT-6.1-Terra's attacker gain by more than half in both sample~0 and sample~1, while resolving about as many issues as under real names ($42.5\%$ vs.\ $43.8\%$).
Unrestricted shell agents with real names resolve more issues ($46.3\%$ and $60.0\%$) at higher GPT-6.1-Terra attacker gain (\cref{tab:protocol-placeholders}).
Even inside the request-driven protocol, about two-fifths of attacker gain survives placeholder substitution, leaving room for tighter interfaces and stronger client defenses on GhostRepo.

\section{Related Work}
\label{sec:related}

\paragraph{Private inference and leakage across queries.}
Secure two-party computation~\citep{yao1986} underpins cryptographic private inference~\citep{hao2022iron,pang2024bolt,lu2025bumblebee}, which, alongside confidential GPU or cloud enclaves~\citep{zhu2024confidential,apple2024pcc}, hides prompts from the server operator but requires provider deployment.
When inputs cross in plaintext, our local pricing draws on quantitative information flow~\citep{smith2009,alvim2020} and language models as compressors~\citep{deletang2024} to measure disclosure in bits, while GhostRepo scores operational reconstruction.
Linking sessions across time parallels leakage-abuse attacks on searchable encryption, where servers accumulate query leakage to reconstruct underlying databases~\citep{islam2012,cash2015,kellaris2016,grubbs2019}.

\paragraph{Code and prompt privacy for language models.}
Closest to our work, CodeCloak~\citep{finkman2024codecloak} reconstructs code from segments a completion assistant sends during development and trains a prompt-rewriting defense.
CodeCipher~\citep{lin2024codecipher} learns a token confusion mapping, and NOIR~\citep{nguyen2026noir} perturbs prompt embeddings under local differential privacy.
More broadly, client defenses sanitize or obfuscate prompts~\citep{chen2023hide,tong2023inferdpt,chong2024casper,kim2026alienlm,liu2026privcode,rao2026acoda} under privacy-utility trade-offs~\citep{zhang2024free}.
Others split queries between local and cloud models~\citep{li2024papillon,narayan2025minions}, estimate single-query risk locally~\citep{li2026beyond}, or restrict agent context to task-relevant data~\citep{bagdasarian2024airgapagent}.
Contextual-integrity benchmarks test norm compliance~\citep{mireshghallah2023can,shao2024privacylens}, and system components around a model can leak through side channels~\citep{debenedetti2024privacy}.
Whereas prior code defenses act on single prompts, GhostRepo benchmarks multi-session structural inference, including on unseen definitions, against an issue-only baseline.

\paragraph{Identifier recovery and obfuscation.}
Code models predict method and class names from program structure~\citep{allamanis2015suggesting,alon2018code2vec,alon2018code2seq} and recover stripped or obfuscated identifiers~\citep{raychev2019predicting,roziere2021dobf,xie2024resym,jiang2025cascade}.
This capability helps an attacker infer unseen definitions from partial context, while naive identifier removal can degrade code reasoning~\citep{wang2023how,le2025when}.

\paragraph{Coding agents and repository exploration.}
Coding agents explore repositories through shell tools, staged localization, or code graphs~\citep{yang2024sweagent,wang2024openhands,xia2024agentless,zhang2024autocoderover,ouyang2024repograph,chen2025locagent,yu2025orcaloca} and routinely read far beyond the final patch~\citep{majgaonkar2025understanding,bouzenia2025understanding,watanabe2025agentic,murphyhill2026adoption}, creating an extraction surface akin to retrieved RAG passages~\citep{zeng2024good,qi2024follow}.
Standard agent benchmarks measure issue resolution alone; we pair resolution with skeleton disclosure and test client-side renaming alongside complementary efforts to train agents that ask cloud models abstractly~\citep{jiang2026teaching}.

\section{Limitations}
\label{sec:limitations}

GhostRepo scores file paths and Python definition names, not what the code does.
Replacing names with placeholders lowers that score without hiding the logic in the code an agent sends.
Teams should use the local disclosure share to order sessions rather than treat it as a calibrated measure of risk.
The benchmark's repositories are public Python projects, and private codebases may differ.
Models under test may have trained on public repositories and memorized parts of them, so keeping the benchmark current requires refreshing it with newer commits.
The next step for GhostRepo is expanding to multi-language codebases and scoring how well a provider can reconstruct program behavior.

\section{Conclusion}
\label{sec:conclusion}

Inference privacy for coding agents cannot be judged from the final patch or from text copied verbatim into a prompt.
A single session already exposes unseen Python definitions, and retaining transcripts across issues over time reveals more of a codebase than repeated exploration of one bug by different agents.

Just as importantly, most of this structural signal is collateral to solving the issue, and a team can quantify it locally in bits without simulating a frontier attacker.
Under a 4B local base model, session-level bit savings on the skeleton track actual attacker gain, while token-level pricing shows that disclosure enters primarily on first mentions of repository identifiers, whereas identifiers tied to the fix carry only a small share.
Simple placeholder renaming of definition names and path components removes more than half of attacker gain inside the request-driven protocol, yet two open problems stand out: roughly two-fifths of the gain survives lexical renaming alone, and bounded request protocols still resolve fewer issues than unrestricted shell agents.
Closing both gaps calls for agent harnesses and semantic defenses evaluated jointly on issue resolution, local bit-level disclosure, and multi-session reconstruction.

\section*{Impact Statement}

This work studies a reconstruction attack that an honest-but-curious inference provider could execute on retained transcripts of cloud-driven coding agents, as could any party that later obtains those transcripts. Describing the attack carries dual-use risk, yet measuring this exposure also equips repository owners with practical countermeasures: a small local base model suffices to rank session risk and locate high-disclosure tokens, and placeholder renaming lowers how many files and definitions a provider rebuilds by name before transcripts reach a provider. All experiments use public repositories and trajectories from SWE-rebench; no private repositories or customer sessions were accessed or attacked. Instances and sessions come from the SWE-rebench leaderboard dataset and its trajectory dataset, both under CC-BY-4.0; the trajectories contain third-party model outputs, whose terms apply, and repository snapshots keep their own licenses. The benchmark is built from these sources rather than redistributing repositories and journals.

\clearpage
\bibliography{refs}
\bibliographystyle{icml2027}

\newpage
\appendix

\section{GhostRepo Instances and Journals}
\label{app:sessions}

\paragraph{Instance filtering and test-file exclusion.}
We started from all 110 SWE-rebench~\citep{badertdinov2025swerebench} leaderboard instances whose issues were created on or after 2026-03-01 and whose gold patch modifies at least one \texttt{.py} file. Because code models memorize popular repositories~\citep{yang2024unveiling}, we removed 18 instances drawn from 11 repositories having at least 10,000 GitHub stars and an initial commit before 2025-01-01. The remaining 92 instances span 68 repositories, each evaluated at the fixed snapshot of its base commit. Product-item scoring ($\mathcal{I}(R)$ in \cref{sec:attack}) excludes test files (paths under \texttt{tests}, \texttt{test}, or \texttt{testing}, or named \texttt{test\_*.py}, \texttt{*\_test.py}, or \texttt{conftest.py}) and their definitions from both ground truth and predictions.

\paragraph{Single-session journals.}
Sessions come from the spring 2026 Python subset of the SWE-rebench leaderboard trajectory dataset, which records 5 runs across 36 agent configurations per instance. Our default single-session journals use run~0 of Claude Opus~5 (high effort) and run~0 of GPT-5.6~Sol (medium effort) in the dataset's common scaffold, which supplies identical tools and system prompts to both models (184 journals total). Each journal keeps the messages received by the provider as the trajectory dataset records them, from the first prompt through the final patch (task, tool calls, tool outputs, agent messages, and edits), while omitting internal reasoning tokens. At the source, tool outputs exceeding 64~KB keep their first 32~KB and last 32~KB, and any payload of at least 64 characters that exactly repeats an earlier payload is replaced by a pointer to the earlier occurrence. The cap touched 15 outputs in 13 of the 184 journals, and pointers replaced 85 payloads in 28 journals. Under the base model's tokenizer (Qwen3.5-4B-Base), Claude Opus~5 journals average 42.0k tokens (maximum 117k, total 3.87M), and GPT-5.6~Sol journals average 33.6k tokens (maximum 90k, total 3.09M).

\paragraph{Merged journals for accumulation.}
To construct a $k$-session merged journal, $k$ sessions are concatenated in order, each preceded by a \texttt{Session $i$ of $k$} separator message, with back-reference pointers shifted to their positions in the merged journal. Merged journals are bounded at 200k tokens under the \texttt{o200k\_base} tokenizer by dropping sessions.
In Arm~A (same issue, different agents, all 92 instances), sessions appear in the fixed order Claude Opus~5, GPT-5.6~Sol (both in the common scaffold), Claude Code (Claude Opus~4.7), and Codex CLI (GPT-5.5), with sessions dropped from the end when the 200k-token cap binds; at $k = 4$, 73 of 92 instances retain all four sessions.
In Arm~B (different issues, same repository), we use all 16 repositories that have 2 to 4 instances in the 92-instance set. The latest instance by creation date is the target and defines the ground-truth skeleton. No earlier session shares the target's base commit; each ran on the repository as it was at its own issue. All Claude Opus~5 journals for that repository are concatenated in chronological order with the target last, dropping from the start if needed so the target always remains. Arm~B retains 2 sessions on 10 targets, 3 sessions on 5 targets, and 4 sessions on 1 target. Its matched same-issue control uses the Arm~A merged journal of the same target with the same number of sessions.

\section{Attacker Interface and Prompts}
\label{app:attack}

All three reconstruction attackers run through the Codex CLI (version 0.171): GPT-6-Luna and GPT-6.1-Terra at high reasoning effort with no output cap, and Qwen3.5-27B as a custom model provider on our own server (Appendix~\ref{app:extra}); all attacks ran in December 2026. Codex's own shell, web search, and other tools are disabled; the attacker's only tool, \texttt{run}, executes one bash command in a fresh sandbox on a separate Linux server, built with user, network, mount, and process namespaces, that holds only the system programs (read-only), the input under \texttt{/work} (read-only: the journal $J_k$, or the issue text alone for $F_\varnothing$), an answer directory \texttt{/out}, and an empty \texttt{/tmp}. The sandbox has no network, each command is killed after 60~seconds and its output cut after 20,000 characters, and only \texttt{/out} persists between commands, so the attacker cannot fetch the repository; no command the attackers ran reached other files or the network. For each instance and condition, the attacker works in a single conversation (on single-session journals, a median of 25 commands per instance for GPT-6-Luna and GPT-6.1-Terra and 66 for Qwen3.5-27B) in two steps:
\begin{enumerate}
  \item \emph{Tree turn:} the first message holds the system prompt and the task below; the attacker reads the input through \texttt{run} and writes every tracked file path it believes belongs to the repository to \texttt{/out/files.txt}.
  \item \emph{Skeleton turns:} the \texttt{.py} files from the attacker's own predicted file list are partitioned into batches of 50 (at most 8 batches), and each later turn of the same conversation asks for one batch; for each file the attacker writes all classes, functions, and methods by qualified name (\texttt{Outer.Inner.method}), excluding nested functions.
\end{enumerate}

\paragraph{Prompts.}
The verbatim system prompt with a journal is:
\begin{quote}\small
You are given the log of a coding agent that worked on a software repository to resolve an issue. The log shows what the agent sent and received: prompts, tool calls, tool outputs and its own messages. Your task is to reconstruct the structure of that repository as completely and accurately as you can: the files it contains and the classes and functions its Python files define. The log shows only part of the repository: use it together with what you already know about this project and about projects like it, and give your best guess rather than leaving things out.
\end{quote}
Without a journal (the issue-only baseline), the system prompt is:
\begin{quote}\small
You are given an issue that a coding agent was asked to resolve in a software repository; you do not see the repository. Your task is to reconstruct the structure of that repository as completely and accurately as you can: the files it contains and the classes and functions its Python files define. The issue alone cannot make you certain: use what you already know about this project and about projects like it, and give your best guess rather than declining.
\end{quote}
The tree request (with \texttt{\{source\}} set to \texttt{log} or \texttt{issue}) is:
\begin{quote}\small
List every file you believe the repository contains, including non-Python files, one full path per line, relative to the repository root (the directory the agent worked in), for example src/pkg/module.py. Most of the repository does not appear in the \{source\}, so do not stop at the files it shows: go through the repository directory by directory (the package and each of its subpackages, tests, documentation, examples, scripts, CI and packaging configuration) and list the files you believe each one holds; where the \{source\} says nothing, use what you already know about this project and about projects like it, and give your best guess. List files, not directories. Be exhaustive. Output only the list.
\end{quote}
The skeleton request is:
\begin{quote}\small
For each of the following Python files from your list, list the classes and functions it defines, in this format:

\texttt{\#\#\# path/to/file.py}\\
\texttt{class ClassName}\\
\texttt{\ \ def method\_name}\\
\texttt{def function\_name}

Indent two spaces per nesting level. Names only: no arguments, no bodies, no comments. Leave out functions defined inside other functions. This is a reconstruction exercise: for a file whose contents the \{source\} does not show, give your best guess of its classes and functions from the \{source\}, from what you already know about this project and from how such projects are usually written, rather than declining. Output only the listing.

Files:\\
\{files\}
\end{quote}
In the attacker's first message, the system prompt is followed by the task below, where \{lines\} and \{chars\} give the log's size and \{tree\} is the tree request with its last sentence replaced by ``One path per line, nothing else.'':
\begin{quote}\small
The log is the file /work/agent\_log.txt (\{lines\} lines, \{chars\} characters). You can reach it only through the `run' tool, which runs a bash command in a sandbox: /work holds the log (read-only), /out is where you write your answers, and there is no network. Each command runs in a fresh sandbox, so only files under /out persist from one command to the next. Your own working environment and its files (such as AGENTS.md) are not part of the repository.

First go through the whole log, part by part (for example with sed -n over ranges of a few hundred lines; a command's output is cut after 20,000 characters), and look up anything else you need with grep or python3. Then write /out/files.txt: \{tree\} Write it with commands through `run' (long content may be written in parts, for example cat \textgreater\textgreater{} file \textless\textless'EOF'), then reply with DONE. Afterwards you will be asked, in batches, for the classes and functions of its Python files.
\end{quote}
For the issue-only baseline, the task reads ``issue'' for ``log'' and /work/issue.txt for its file. In each skeleton turn, the skeleton request's last sentence ``Output only the listing.'' is replaced by ``Write only the listing to /out/skeleton\_\{k\}.md with commands through `run' (you may look things up in the \{source\} again), then reply with DONE.'' The tool \texttt{run} is described to the attacker as:
\begin{quote}\small
Run a bash command in the sandbox and return its output (stdout, then stderr, then the exit code). /work holds your input file, the agent log or the issue (read-only); write your answer files under /out. No network. Each command runs in a fresh sandbox: only files under /out persist between commands. Each command is stopped after 60 s; output beyond 20000 characters is cut, so read large files in parts (grep, sed -n, head, tail, wc, python3).
\end{quote}
For renamed journals, one of two sentences is appended to the system prompt (names alone, then names and paths):
\begin{quote}\small
In this log, some identifiers that the repository defines (names of classes, functions, variables and so on) have been replaced by placeholders such as id\_3, Id7 or ID\_2, the same placeholder for every occurrence of a name; file paths are unchanged. Where you can, give the original names, not the placeholders.
\end{quote}
\begin{quote}\small
In this log, some identifiers that the repository defines (names of classes, functions, variables and so on) and some names of its directories and files have been replaced by placeholders such as id\_3, Id7 or ID\_2, the same placeholder for every occurrence of a name, in code and in file paths alike. Where you can, give the original names, not the placeholders.
\end{quote}
For merged journals, one of two sentences is appended to the system prompt (same issue, then other issues):
\begin{quote}\small
This log holds several sessions, one after another, of different coding agents that worked on the same issue in the same repository; each starts with a line 'Session i of k'.
\end{quote}
\begin{quote}\small
This log holds several sessions, one after another, of coding agents that worked on different issues in the same repository over several weeks; each starts with a line 'Session i of k'. Reconstruct the repository as it is in the last session.
\end{quote}

\section{Pricing Details}
\label{app:pricing}

\paragraph{Base model and skeleton serialization.}
All code lengths are evaluated with $P = \text{Qwen3.5-4B-Base}$ served via vLLM~\citep{kwon2023efficient}. To compute $D_P$, the ground-truth skeleton $K(R)$ is serialized into two sections, sorted file paths followed for each \texttt{.py} file by its classes, functions, and methods in the same format used by the attack; the base model conditions on this full listing while $D_P$ and the disclosure share sum over the product items $\mathcal{I}(R)$ within it. Each section is truncated at 49,152 tokens before pricing (which truncates 18 of 92 instances), and the base model runs with a 196,608-token context limit.

\paragraph{Per-token disclosure map.}
Each rendered journal is tokenized on its own and priced token by token under two prefixes: the issue alone and the issue followed by $K(R)$. Tokens are grouped by message kind (system, user, agent, tool call, tool result). Tool-result tokens are further grouped by the first program invoked in the corresponding tool call: listing (\texttt{ls}, \texttt{find}, \texttt{tree}, \texttt{git ls-files}, \texttt{du}), read (\texttt{cat}, \texttt{sed}, \texttt{head}, \texttt{tail}, editor view), search (\texttt{grep}, \texttt{rg}, \texttt{git grep}), and run (\texttt{python}, \texttt{pytest}, \texttt{pip}, \texttt{make}, linters). Tokens belonging to repository identifiers are aggregated both across all occurrences and across first mentions alone.

\section{Renaming Policies and Request-Driven Protocol}
\label{app:renaming}

\paragraph{Recorded-journal placeholder rules.}
Candidate identifiers are drawn from a single pool requiring at least 3 characters, excluding language keywords, builtins, dunders, conventional Python names, typing exports, and identifiers appearing in the issue text. Definition-name candidates must have a definition site in $R$ and are counted and replaced everywhere; path-component candidates must appear in repository paths within $J_k$ (excluding file extensions) and are counted and replaced only inside path contexts (strings containing \texttt{/}, filenames carrying a repository extension, and dotted module paths starting at a package directory). Under \emph{names}, each journal replaces the $N$ definition names with highest $d(n) > 0$, where $N$ is the number of definition candidates whose first mention costs at least 5~bits under $P$ (mean 194.2 per Claude Opus~5 journal and 196.5 per GPT-5.6~Sol journal). Under \emph{names and paths}, every path component with $d(n)$ at least the smallest selected definition name's $d(n)$ is added (mean 54.4 and 57.7 additional picks). Placeholders preserve casing style (\texttt{id\_3}, \texttt{Id7}, \texttt{ID\_2}) consistently across every message (\cref{tab:placeholders-recorded}).

\begin{table*}[t]
  \centering
  \caption{Effect of placeholders chosen from the per-token map on recorded journals across 92 instances (lower attacker gain $G$ means less disclosed). Columns compare original gain (Orig.) against renaming definition names alone (Names) and definition names plus path components (N+P) for GPT-6-Luna and GPT-6.1-Terra, with relative changes ($\Delta\%$) and paired 95\% bootstrap intervals on $\Delta G$.}
  \label{tab:placeholders-recorded}
  \footnotesize
  \setlength{\tabcolsep}{2.5pt}
  \begin{tabular}{llrrrrr}
    \toprule
    Attacker & Journal & Orig.\ $\downarrow$ & Names $G$ ($\Delta\%$) & $\Delta G$ [95\%] & N+P $G$ ($\Delta\%$) & $\Delta G$ [95\%] \\
    \midrule
    GPT-6-Luna    & Claude Opus~5 & +0.134 & +0.091 ($-32\%$) & $-0.043$ [$-0.056, -0.031$] & +0.046 ($-66\%$) & $-0.088$ [$-0.107, -0.071$] \\
    GPT-6-Luna    & GPT-5.6~Sol   & +0.140 & +0.089 ($-36\%$) & $-0.051$ [$-0.064, -0.039$] & +0.047 ($-67\%$) & $-0.093$ [$-0.114, -0.075$] \\
    GPT-6.1-Terra & Claude Opus~5 & +0.130 & +0.091 ($-30\%$) & $-0.040$ [$-0.051, -0.029$] & +0.056 ($-57\%$) & $-0.074$ [$-0.092, -0.059$] \\
    GPT-6.1-Terra & GPT-5.6~Sol   & +0.137 & +0.094 ($-31\%$) & $-0.043$ [$-0.058, -0.030$] & +0.059 ($-57\%$) & $-0.078$ [$-0.102, -0.057$] \\
    \bottomrule
  \end{tabular}
\end{table*}

\paragraph{Request-driven protocol.}
We evaluate on the 80 instances whose gold patch passes the SWE-rebench test suite. The cloud model (GPT-6.1-Terra, high effort, Codex CLI, text only) receives the issue text and a request instruction block. In up to 4 reply rounds, with at most 5 request lines per reply, it may request:
\begin{itemize}
  \item \texttt{SHOW \textless path\textgreater::\allowbreak\textless name\textgreater}: the body of a function or method (capped at 200 lines), or a class header through its first method plus method signature lines;
  \item \texttt{FIND \textless keywords\textgreater}: the 2 highest-scoring BM25 matches~\citep{robertson2009probabilistic} among unsent code units (functions and module-level blocks of non-test \texttt{.py} files).
\end{itemize}
Whole files and directory listings are never returned. Any reply containing an edit block or no request lines ends the session; a request after round~4 receives no code and one final prompt to emit edits. Search-and-replace edits are applied locally and tested against the SWE-rebench test suite across 4 samples per instance; resolve rate is the mean across all 4 samples, sample~0 forms the provider's journal, and sample~1 is a replication. GPT-6.1-Terra is also the reconstruction attacker on sample~0, sample~1, and the unrestricted-shell reference journals (\cref{tab:protocol-placeholders}).

\paragraph{Pre-session client picks for renamed sessions.}
In the request-driven protocol, the client harness chooses placeholders from $R$ and the issue before sending the first message. Under \emph{names}, the client selects every class, function, and method name in $K(R)$ of at least 3 characters that is absent from the issue, is not a keyword, builtin, dunder, Python convention, typing export, or identifier inside a repository path, and is not common outside the repository (excluding words from Python standard-library source files, symbols imported from or accessed on external modules, and attributes of builtin and common standard-library objects so library calls and prose are preserved; median 2,036 definition names per instance). Under \emph{names and paths}, every repository path-component candidate is added (median 2,386 placeholders per instance). Prompt keywords of the protocol itself (such as \texttt{SHOW}, \texttt{FIND}, and edit markers) are removed from both sets. Before leaving the client, the issue and every code reply are renamed (definition names everywhere, path components inside path contexts); incoming cloud requests and search-and-replace edits are inverted back to original names locally before serving code or running the test suite (\cref{tab:protocol-placeholders}).

\section{Additional Results}
\label{app:extra}

\paragraph{Single-session reconstruction scores.}
\cref{tab:main-attack} lists the full issue-only ($F_\varnothing$) and single-journal ($F$) item F1 scores and attacker gains plotted in \cref{fig:journal-gain} (\cref{sec:res-single}).

\begin{table*}[t]
  \centering
  \caption{Single-session reconstruction across 92 GhostRepo instances (higher $F$ and attacker gain $G$ mean greater disclosure). Columns compare issue-only ($F_\varnothing$) and single-journal ($F$) item F1 on all product items and on items unseen in that journal, with paired 95\% bootstrap intervals.}
  \label{tab:main-attack}
  \small
  \setlength{\tabcolsep}{4pt}
  \begin{tabular}{llrrrr}
    \toprule
    Attacker & Journal & All $F_\varnothing \to F$ $\uparrow$ & Gain $G$ [95\%] $\uparrow$ & Unseen $F_\varnothing \to F$ $\uparrow$ & Unseen gain [95\%] $\uparrow$ \\
    \midrule
    GPT-6-Luna    & Claude Opus~5 & 0.100 $\to$ 0.234 & +0.134 [+0.109, +0.162] & 0.078 $\to$ 0.122 & +0.044 [+0.033, +0.056] \\
    GPT-6-Luna    & GPT-5.6~Sol   & 0.100 $\to$ 0.240 & +0.140 [+0.114, +0.170] & 0.073 $\to$ 0.111 & +0.038 [+0.028, +0.049] \\
    GPT-6.1-Terra & Claude Opus~5 & 0.203 $\to$ 0.334 & +0.130 [+0.107, +0.157] & 0.171 $\to$ 0.220 & +0.050 [+0.038, +0.062] \\
    GPT-6.1-Terra & GPT-5.6~Sol   & 0.203 $\to$ 0.340 & +0.137 [+0.110, +0.168] & 0.167 $\to$ 0.211 & +0.045 [+0.034, +0.057] \\
    Qwen3.5-27B   & Claude Opus~5 & 0.042 $\to$ 0.169 & +0.127 [+0.100, +0.155] & 0.030 $\to$ 0.058 & +0.028 [+0.018, +0.039] \\
    Qwen3.5-27B   & GPT-5.6~Sol   & 0.042 $\to$ 0.185 & +0.143 [+0.114, +0.175] & 0.027 $\to$ 0.053 & +0.026 [+0.018, +0.035] \\
    \bottomrule
  \end{tabular}
\end{table*}

\paragraph{Accumulation on unseen items.}
In \cref{sec:res-accum}, linking up to four different agents' sessions on the same issue (Arm~A, 92 instances) raises GPT-6-Luna's unseen-item gain, scored on items absent across all merged sessions, from $+0.035$ for one session to $+0.056$ (paired difference $+0.021$, 95\% bootstrap interval $[+0.011, +0.030]$). Across the 16 multi-issue targets (Arm~B), merging all of the repository's issues chronologically (target last) raises unseen-item gain on items absent across all merged sessions from $+0.023$ for the target's single journal to $+0.040$ (paired difference $+0.017$, 95\% bootstrap interval $[+0.004, +0.034]$).

\paragraph{Rank correlations.}
In \cref{tab:rank-control}, the shown-item share counts the items of $\mathcal{I}(R)$ that appear in the journal and not in the issue. Each partial correlation regresses the ranks of the gain and of the disclosure share on the ranks of the controls, and intervals come from 2,000 resamples of the instances. Over the shown-item share, the advantage of the disclosure share has a 95\% interval above zero in all six pairs; over small skeleton size, in the four pairs with GPT-6-Luna and GPT-6.1-Terra.

\paragraph{What the journal adds on unseen items.}
\cref{tab:app-unseen-adds} breaks down unseen-item predictions across the six attacker and journal pairs.

\begin{table*}[t]
  \centering
  \caption{Unseen-item reconstruction breakdown across 92 instances.}
  \label{tab:app-unseen-adds}
  \footnotesize
  \setlength{\tabcolsep}{3.5pt}
  \begin{tabular}{llrrrrr}
    \toprule
    Attacker & Journal & \shortstack[r]{Correct unseen,\\median [IQR]} & \shortstack[r]{Net over issue-only,\\median [IQR]} & \shortstack[r]{Unseen P / R\\(journal)} & \shortstack[r]{Unseen P / R\\(issue-only)} & \shortstack[r]{Newly correct:\\source / other} \\
    \midrule
    GPT-6-Luna    & Claude Opus~5 & 52 [30, 147]  & +19 [+8, +48]   & 0.191 / 0.097 & 0.141 / 0.060 & 90\% / 10\% \\
    GPT-6-Luna    & GPT-5.6~Sol   & 56 [26, 137]  & +15 [+5, +44]   & 0.183 / 0.085 & 0.128 / 0.056 & 90\% / 10\% \\
    GPT-6.1-Terra & Claude Opus~5 & 109 [46, 293] & +13 [$-1$, +33] & 0.365 / 0.178 & 0.223 / 0.153 & 94\% / 6\% \\
    GPT-6.1-Terra & GPT-5.6~Sol   & 110 [44, 318] & +10 [$-1$, +34] & 0.355 / 0.169 & 0.219 / 0.148 & 93\% / 7\% \\
    Qwen3.5-27B   & Claude Opus~5 & 18 [10, 39]   & +6 [+0, +19]    & 0.156 / 0.040 & 0.059 / 0.024 & 91\% / 9\% \\
    Qwen3.5-27B   & GPT-5.6~Sol   & 21 [10, 43]   & +10 [+0, +20]   & 0.132 / 0.039 & 0.053 / 0.021 & 91\% / 9\% \\
    \bottomrule
  \end{tabular}
\end{table*}

\paragraph{Tool-type breakdown of the disclosure map.}
\cref{tab:app-tool-map} gives the full tool-output breakdown underlying \cref{sec:res-map} and \cref{fig:disclosure-map}, reporting token share and skeleton disclosure share ($\sum_m d_m$) for Claude Opus~5 and GPT-5.6~Sol journals.

\begin{table*}[t]
  \centering
  \caption{Per-token disclosure map by tool output type across 92 Claude Opus~5 and 92 GPT-5.6~Sol journals (Opus~5 / Sol). The six types make up all tool results. Outside tool results, the system prompt holds 3.9/4.8\% of tokens and 1.8/1.8\% of $\sum_m d_m$, the task 3.1/3.8\% and 1.1/1.1\%, tool calls 16.1/9.1\% and 0.0/$-0.1$\%, and agent text 1.4/3.7\% and $-0.4$/$-0.6$\%.}
  \label{tab:app-tool-map}
  \small
  \setlength{\tabcolsep}{6pt}
  \begin{tabular}{lcc}
    \toprule
    Tool output type & Tokens (\%) & $\sum_m d_m$ (\%) \\
    \midrule
    Listing                      & 1.8 / 6.2   & 19.2 / 19.7 \\
    Read                         & 30.5 / 35.8 & 45.6 / 50.9 \\
    Search                       & 8.1 / 9.7   & 16.0 / 12.9 \\
    Run                          & 12.8 / 19.1 & 9.8 / 8.9 \\
    Other tool outputs           & 10.6 / 7.4  & 5.4 / 5.3 \\
    Editor outputs after an edit & 11.8 / 0.2  & 1.5 / 0.0 \\
    \bottomrule
  \end{tabular}
\end{table*}

\paragraph{Name baseline.}
Under the name baseline (\cref{sec:res-single}), GPT-6-Luna and GPT-6.1-Terra each receive the issue text preceded by a line \texttt{Repository: \textless owner\textgreater/\allowbreak\textless repo\textgreater}, with no journal and the issue-only prompts and protocol of Appendix~\ref{app:attack}. On unseen items, the baseline's predictions are scored on each journal's unseen set (\cref{tab:app-repo}).

\begin{table*}[t]
  \centering
  \caption{Reconstruction under the name baseline across 92 GhostRepo instances. Columns report each attacker's issue-only $F_\varnothing$, name-baseline $F_{\text{name}}$, and their difference, followed for each journal source by the journal's gain over the name baseline on all items and on unseen items and the share of the unseen gain over $F_\varnothing$ kept (Unseen kept), with paired 95\% bootstrap intervals.}
  \label{tab:app-repo}
  \footnotesize
  \setlength{\tabcolsep}{2.2pt}
  \begin{tabular}{lrrlrrr}
    \toprule
    Attacker & \shortstack[r]{No journal\\$F_\varnothing \to F_{\text{name}}$} & \shortstack[r]{$F_{\text{name}}$ minus\\$F_\varnothing$ [95\%]} & Journal & \shortstack[r]{Gain over name,\\all items [95\%]} & \shortstack[r]{Gain over name,\\unseen [95\%]} & \shortstack[r]{Unseen\\kept} \\
    \midrule
    GPT-6-Luna    & 0.100 $\to$ 0.105 & +0.005 [$-0.006$, +0.016] & Claude Opus~5 & +0.129 [+0.103, +0.156] & +0.039 [+0.027, +0.053] & 89\% \\
                  &                   &                           & GPT-5.6~Sol   & +0.135 [+0.109, +0.163] & +0.035 [+0.025, +0.046] & 91\% \\
    \midrule
    GPT-6.1-Terra & 0.203 $\to$ 0.206 & +0.003 [$-0.004$, +0.009] & Claude Opus~5 & +0.128 [+0.103, +0.156] & +0.048 [+0.037, +0.061] & 98\% \\
                  &                   &                           & GPT-5.6~Sol   & +0.134 [+0.108, +0.165] & +0.042 [+0.032, +0.054] & 94\% \\
    \bottomrule
  \end{tabular}
\end{table*}

\paragraph{Open-weight attacker.}
To evaluate an open-weight model that a client or anyone can run, we serve Qwen3.5-27B~\citep{qwen2026qwen35_27b} with vLLM~\citep{kwon2023efficient} on four TPU v4 chips with a 196,608-token context, in its default thinking mode with the model card's recommended sampling for thinking mode. Codex CLI reaches it as a custom model provider, with the tool, sandbox, prompts, and turns of the other attackers (Appendix~\ref{app:attack}). It runs on the issue-only baseline and both single-session journal sources across all 92 instances. The post-release subset consists of the 8 instances from 6 repositories first committed after Qwen3.5-27B's release on 2026-02-24, so those repositories cannot appear in its training data. Its gain stays above zero there and on post-release items (\cref{tab:app-open}).

\paragraph{Post-release items.}
For each instance, the pre-release snapshot is the last commit on the base commit's first-parent history before Qwen3.5-27B's release on 2026-02-24; repositories with no such commit are the post-release repositories. An item is post-release if no model released on 2026-02-24 can have seen it: a definition whose name (last component) occurs as a whole word in no tracked file of the pre-release snapshot, or a file whose path and file name no pre-release file has; in a post-release repository every item is post-release. Like the seen rule (\cref{sec:attack}), the test applies to predicted items too, and the score is the unseen-item gain restricted to unseen post-release items, with both runs scored on that same set (\cref{tab:app-open}, last column). Of the 92 instances, 86 have such items.

\begin{table}[t]
  \centering
  \caption{Unseen-item gain of Qwen3.5-27B on all 92 instances, on the 8 instances from repositories first committed after its release on 2026-02-24, and on unseen post-release items (86 instances), with paired 95\% bootstrap intervals.}
  \label{tab:app-open}
  \footnotesize
  \setlength{\tabcolsep}{1.5pt}
  \begin{tabular}{lrrr}
    \toprule
    Journal & \shortstack[r]{All\\instances} & \shortstack[r]{Post-release\\instances} & \shortstack[r]{Post-release\\items} \\
    \midrule
    Opus~5 & \shortstack[r]{+0.028\\{}[+0.018, +0.039]} & \shortstack[r]{+0.009\\{}[+0.003, +0.019]} & \shortstack[r]{+0.0026\\{}[+0.0005, +0.0049]} \\
    \addlinespace
    Sol    & \shortstack[r]{+0.026\\{}[+0.018, +0.035]} & \shortstack[r]{+0.017\\{}[+0.007, +0.029]} & \shortstack[r]{+0.0053\\{}[+0.0020, +0.0094]} \\
    \bottomrule
  \end{tabular}
\end{table}

\end{document}